\documentclass[11pt]{article}
\usepackage[T1]{fontenc}
\usepackage{lmodern}
\usepackage[margin=1in]{geometry}
\usepackage{amsmath,amssymb}
\usepackage{graphicx}
\usepackage{booktabs}
\usepackage{xcolor}
\usepackage{listings}
\usepackage{enumitem}
\usepackage{caption}
\usepackage{tikz}
\usetikzlibrary{positioning,arrows.meta}
\usepackage[hidelinks]{hyperref}

\newcommand{\code}[1]{\texttt{\detokenize{#1}}}
\setlist{itemsep=2pt,topsep=4pt}
\title{\textbf{From 36,383 Structures to a Short List:}\\
How We Predict the Spin--Orbit Spillage with OGCNN}
\author{Tanveer Muntaseer and Paul C. H. Li}
\date{Department of Chemistry, Simon Fraser University, Burnaby, BC V5A 1S6, Canada\\[6pt]\small Trained on 11,376 JARVIS spillages and applied to a Materials Project list, on a laptop}

\begin{document}
\emergencystretch=3em
\maketitle

\begin{abstract}
\noindent
Computing the spin--orbit spillage of one material with DFT takes two self-consistent
calculations and a post-processing step; on a laptop this was about 20 minutes for
BaMg$_2$Bi$_2$ \cite{nguyen}. That is fine for one material and impossible for tens of
thousands. This note explains how we trained the Orbital Graph Convolutional Neural Network
(OGCNN) \cite{ogcnn} to predict the spillage directly from a crystal structure, and then used it
on a list of 36,383 Materials Project structures. The training data are the 11,376 materials
in JARVIS-DFT \cite{jarvis} that have a published spillage. On 1,139 materials the model never
saw, the regression error (MAE) is 0.41 and the classifier's ROC AUC is 0.79, close to
published graph networks on the same target. BaMg$_2$Bi$_2$, held out of training completely,
is predicted at 1.98 against 2.075 from DFT. We built the 36,383 input structures automatically
(half from JARVIS, half through the Materials Project API), output a predicted spillage,
a probability and the DFT band gap for each, flagged predictions that the model cannot be
trusted on, and arrived at 44 candidates. We compare the predictions with an earlier OGCNN run on the
same list and found consistency in 77\% (34/44) of the candidates.
\end{abstract}

\section{The 30-second picture}
The spillage $\eta$ \cite{spillage} measures how much the filled electronic states of a material
change when spin--orbit coupling (SOC) is considered. A large spillage signals a band
inversion and therefore a candidate topological material. JARVIS computed spillage for about
11,000 materials \cite{choudhary2019}; Lucas's note \cite{nguyen} reproduced one of those numbers
(2.094 vs 2.075 for BaMg$_2$Bi$_2$) with Quantum ESPRESSO.

A crystal graph neural network can learn the map ``crystal structure $\to$ spillage'' from those
11,000 examples and then apply the trained model to any new structure in a fraction of a second. OGCNN is
such a network: it turns a crystal structure into a graph (atoms are nodes, neighbours are edges),
describes every atom by its chemistry and by its orbital environment, and outputs one
number. It is not a replacement for DFT. It is a screening tool that tells us which few materials
out of tens of thousands are worth a DFT calculation.

\section{The pipeline at a glance}
\begin{center}
\begin{tikzpicture}[
  box/.style={draw,rounded corners=2pt,align=center,font=\small,minimum height=1.05cm,text width=3.3cm,fill=#1},
  box/.default=white, arr/.style={-{Stealth[length=2.2mm]},thick}]
\node[box=blue!8] (j) {\textbf{1. JARVIS dft\_3d}\\11,376 materials\\with a DFT spillage};
\node[box=blue!8,right=0.55cm of j] (d) {\textbf{2. Dataset}\\CIF files, labels,\\atom\_init.json};
\node[box=orange!12,right=0.55cm of d] (f) {\textbf{3. Features}\\data.py, computed\\once and cached};
\node[box=green!12,below=0.75cm of f] (t) {\textbf{4. Train}\\main.py: regression\\and classification};
\node[box=blue!8,below=0.75cm of j] (p) {\textbf{5. Paul's list}\\36,383 Materials\\Project IDs};
\node[box=blue!8,right=0.55cm of p] (s) {\textbf{6. Structures}\\18,354 from JARVIS\\18,025 from MP API};
\node[box=orange!12,below=0.75cm of s] (f2) {\textbf{7. Features}\\same data.py code};
\node[box=green!12,right=0.55cm of f2] (pr) {\textbf{8. Predict}\\spillage, probability,\\+ DFT band gap};
\node[box=red!8,below=0.75cm of f2] (fl) {\textbf{9. Flags}\\gap window, heavy\\element, f-electrons};
\node[box=red!8,right=0.55cm of fl] (c) {\textbf{10. Short list}\\44 candidates};
\draw[arr] (j)--(d); \draw[arr] (d)--(f); \draw[arr] (f)--(t);
\draw[arr] (p)--(s); \draw[arr] (s)--(f2); \draw[arr] (f2)--(pr); \draw[arr] (t)--(pr);
\draw[arr] (pr.south) |- ++(0,-0.3) -| (fl.north); \draw[arr] (fl)--(c);
\end{tikzpicture}
\end{center}
The top row builds the model once (about an hour of GPU time). The bottom rows apply the model.
Orange boxes are the expensive step in both: computing the features of each structure
(Section~3). The training itself is cheap in comparison.

\section{What OGCNN sees: the inputs}
OGCNN reads a folder containing three kinds of file, the same layout as CGCNN \cite{cgcnn}:
\begin{itemize}
\item one \code{<id>.cif} per material (the crystal structure only: cell and atom positions);
\item \code{id_prop.csv}, one line per material: \code{mp-id, target value} (JARVIS IDs for the training set);
\item \code{atom_init.json}, encodes a fixed table of element properties.
\end{itemize}
From each CIF, \code{ogcnn/data.py} builds three blocks of numbers.

\paragraph{92 atomic features per atom.}
These come from \code{atom_init.json}, not from the CIF. The file stores, for each of 100
elements, a vector of 92 zeros and ones. The json file does not store the property values: each of nine
properties is divided into ranges (bins) and the element gets a 1 in the bin its value falls
into \cite{cgcnn}. That is why a JSON viewer only shows 0s and 1s. Decoding it needs the bin
layout, which we recovered and checked against pymatgen's element data:
\begin{center}\small
\begin{tabular}{lrl}
\toprule
property \cite{cgcnn} & bins & range \\
\midrule
group number & 19 & bin 0 = lanthanides/actinides, then groups 1--18\\
period & 7 & 1--7\\
electronegativity & 10 & 0.5--4.0\\
covalent radius & 10 & 25--250 pm\\
valence electrons & 12 & 1--12\\
first ionization energy & 10 & $\ln$(eV) from 1.3 to 3.3\\
electron affinity & 10 & $-3.0$ to 3.7 eV\\
block & 4 & s, p, d, f\\
atomic volume & 10 & $\ln$(cm$^3$/mol) from 1.5 to 4.3\\
\midrule
total & 92 & \\
\bottomrule
\end{tabular}
\end{center}
Group, period and block match pymatgen for all 100 elements; a few electronegativities sit one
bin away because CGCNN used an older table of values. Two consequences matter later. First,
nothing in these 92 numbers describes relativity or SOC directly. Second, the bins are coarse:
Pb and Bi differ only in group and valence-electron count.

In \code{main.py} the line
\begin{lstlisting}[language=Python]
orig_atom_fea_len = structures[0][0].shape[-1]     # 92 features per atom
\end{lstlisting}
does not read these features. \code{structures[0][0]} is the table of atomic features of the
first material (one row per atom, one column per feature) that \code{data.py} has already
built; \code{.shape[-1]} is simply its number of columns, 92, used to size the first layer of
the network. Adding a column to \code{atom_init.json} would therefore be picked up
automatically.

\paragraph{Orbital field matrix (OFM), 1,056 numbers per atom.}
This is what OGCNN adds to CGCNN \cite{ogcnn,ofm}. Each element's valence electron configuration
is written as 32 slots ($s^1$, $s^2$, $p^1\dots p^6$, $d^1\dots d^{10}$, $f^1\dots f^{14}$). For every atom, its
neighbours are found with a Voronoi construction and their slots are combined, weighted by the
solid angle each neighbour subtends and by distance, into a $32\times33$ matrix: which orbitals
of this atom sit next to which orbitals of its neighbours.

\paragraph{Neighbour features, 41 per bond.}
For each atom, its 12 nearest neighbours within 8~\AA, with the distance expanded in 41
Gaussian functions.

\paragraph{The network.}
The 92 atomic and 1,056 orbital numbers are joined (1,148 per atom) and compressed through two
layers (768, then 1,536 numbers), passed through three graph convolutions that mix each atom
with its neighbours, averaged over all atoms of the crystal, and sent to a final layer that
outputs one number (regression) or two probabilities (classification). We used the published
model \cite{ogcnn} unchanged.

\section{Training data from JARVIS}
JARVIS-DFT \cite{jarvis} is free (public domain, NIST) and is downloaded with one command of the
\code{jarvis-tools} package. Of its 93,902 entries, 11,377 materials have a spin--orbit spillage. Our
script \code{make_ogcnn_dataset.py} writes a CIF for each material, the label file and the atom table.
It takes 7 seconds; nothing is done by hand.

\begin{figure}[h]
\centering\includegraphics[width=0.62\textwidth]{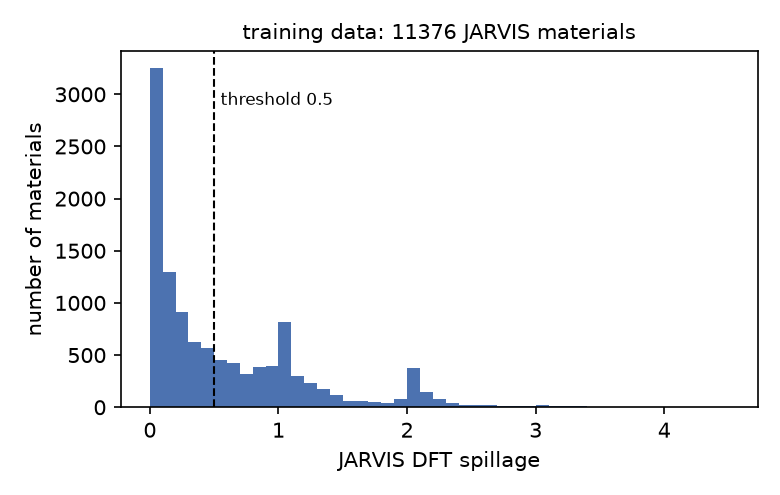}
\caption{Spillage of the 11,376 training materials. Values cluster near whole numbers because
the spillage roughly counts inverted bands.}
\label{fig:hist}
\end{figure}

We held out BaMg$_2$Bi$_2$ (JVASP-4053) so it could serve as a blind test, leaving 11,376, see
Figure~\ref{fig:hist}. Most materials have small spillage; 4,705 (41\%) are
above 0.5, the threshold we use for ``likely topological''. About 80\% of them are metals
(DFT gap of zero), which matters in Section~8.

The data are split at random into 9,100 training, 1,137 validation and 1,139 test materials.
The model learns from the first group, the validation group decides which epoch to keep, and
the test group is only used at the end to measure the error.

\section{Changes to the OGCNN code}
We used the published code (github.com/RishikeshMagar/OGCNN, branch
Orbital-Graph-Convolutional-Neural-Network, commit \code{cc6efb8}). None of our changes
alter the model or the features; they make it run faster, run at all on current software, and
give reproducible numbers. The full diff is 22 added and 9 removed lines.

\begin{enumerate}
\item \textbf{Feature cache} (\code{data.py}). The original computes the features of every
structure during the first epoch, on one CPU core, and keeps them only in memory, so every new
training run and every prediction computes them again. We save them to disk the first time
(\code{_feature_cache/<id>.pt}) and load them afterwards.
\item \textbf{Oxidation-state labels} (\code{data.py}). Materials Project CIFs label some atoms
as ions, e.g.\ \code{Ti4+}. The OFM code looked elements up by that label and crashed. We look
them up by element symbol instead:
\begin{lstlisting}[language=Python]
EP = str(crystal[i].specie)          # before: 'Ti4+' -> KeyError
EP = crystal[i].specie.symbol        # after:  'Ti'
\end{lstlisting}
\item \textbf{Fixed random seed} (\code{main.py}), so the train/validation/test split and the
starting weights are the same in every run, and runs can be compared.
\item \textbf{Current PyTorch} (\code{main.py}, \code{predict.py}). Loading a saved model now
needs \code{weights_only=False}.
\end{enumerate}
Two new scripts sit next to the original ones. \code{precompute_features.py} runs the
\code{data.py} feature step for a whole folder in parallel (12 processes) and fills the cache
before training or prediction. \code{predict_dir.py} loads a trained model and predicts a
folder of CIFs and writes one prediction per structure; we use it instead of \code{predict.py},
which scores its predictions against the (unknown) target column and crashes when the folder
holds a single structure.

\section{Training and results}
Both models use the published settings: SGD with learning rate $5\times10^{-4}$ and momentum
0.9, batch size 32, 100 epochs. On the laptop GPU one epoch takes about 35 seconds, so each
run is about an hour. The kept model is the epoch with the best validation score.

\subsection{Regression: predicting the spillage number}
\begin{center}\small
\begin{tabular}{lcc}
\toprule
test set, 1,139 materials & this work & reference (same JARVIS target)\\
\midrule
MAE & \textbf{0.407} & ALIGNN 0.35, CGCNN 0.40, CFID 0.39 \cite{alignn}\\
predict-the-mean baseline (MAD) & 0.498 & 0.52 \cite{alignn}\\
RMSE & 0.604 & \\
Pearson $r$ / Spearman $\rho$ & 0.47 / 0.54 & \\
BaMg$_2$Bi$_2$, held out (DFT 2.075) & 1.98 & \\
\bottomrule
\end{tabular}
\end{center}

\begin{figure}[h]
\centering
\includegraphics[width=0.43\textwidth]{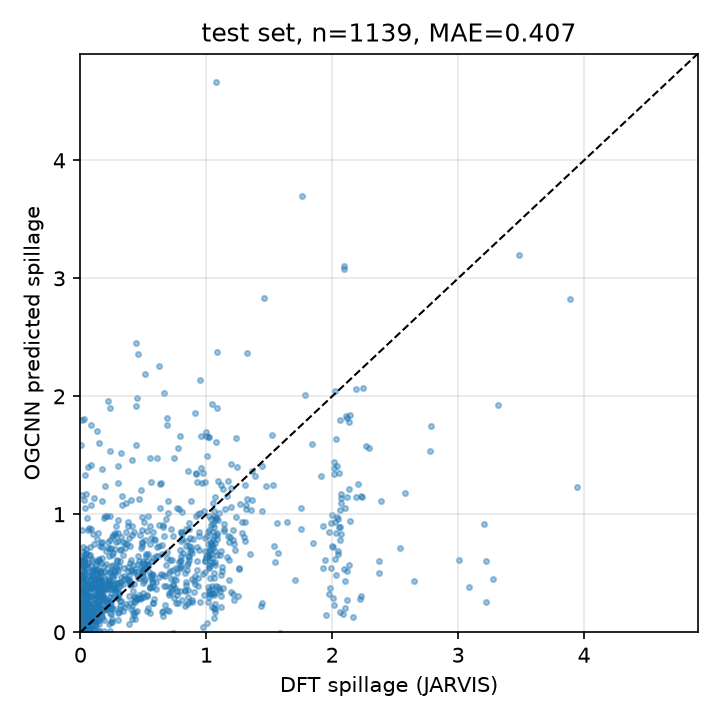}\hfill
\includegraphics[width=0.52\textwidth]{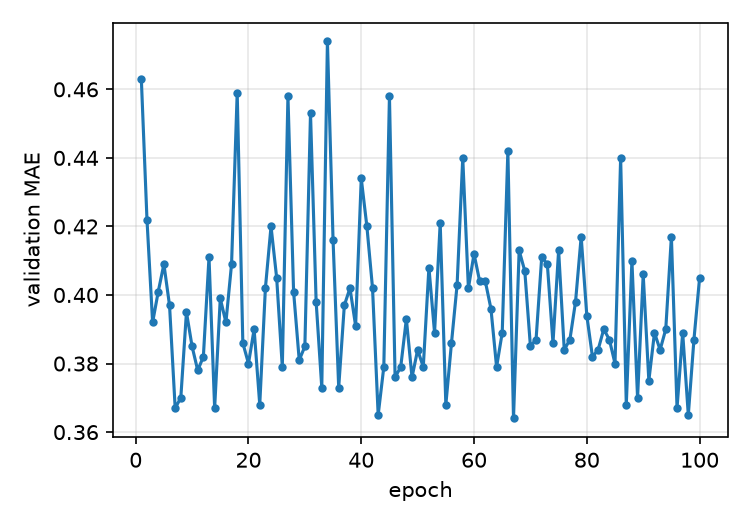}
\caption{Left: predicted against DFT spillage for the test set. Right: validation MAE per
epoch.}
\label{fig:reg}
\end{figure}

Reading Figure~\ref{fig:reg}: the model separates small from large spillage, but it predicts
smooth values while the DFT values sit near 0, 1, 2 and 3, and it underestimates the rare large
values. The validation error stops improving after about 10 epochs and then fluctuates.
Lowering the learning rate at epochs 25 and 60 made training smoother but did not lower the
best validation error (0.367 vs 0.364). The test MAE moves between 0.39 and 0.41 depending on
which epoch is kept, so differences smaller than that between models are noise.

\subsection{Classification: likely topological or not}
The same network can instead output the probability that the spillage is above 0.5.

\begin{center}\small
\begin{tabular}{lcc}
\toprule
test set, 1,139 materials (460 above 0.5) & this work & reference\\
\midrule
ROC AUC & \textbf{0.791} & $\approx$0.81 \cite{choudhary2021}\\
accuracy / precision / recall (at $P>0.5$) & 0.72 / 0.66 / 0.65 & \\
BaMg$_2$Bi$_2$, held out & $P = 0.99$ & \\
\bottomrule
\end{tabular}
\end{center}

\begin{figure}[h]
\centering\includegraphics[width=0.40\textwidth]{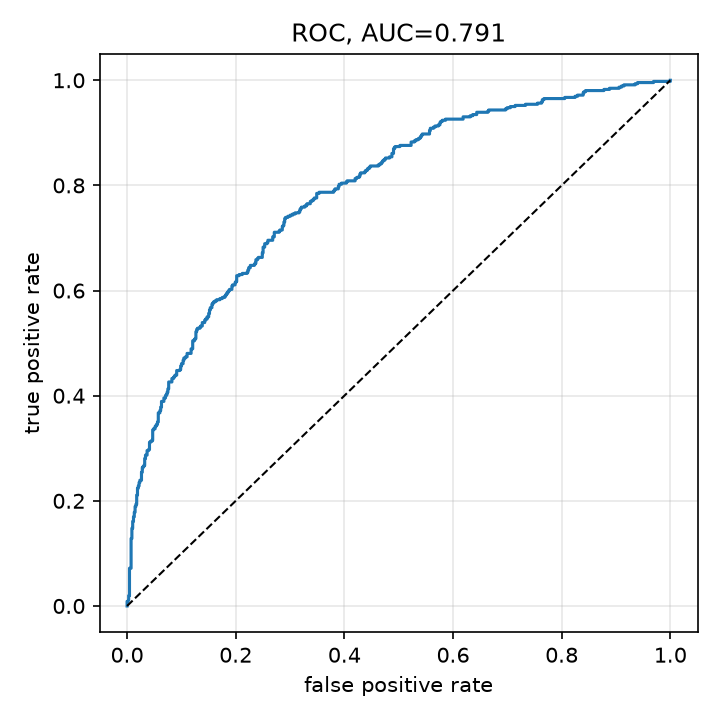}
\caption{ROC curve of the classifier. An AUC of 0.79 means a random topological insulator is
ranked above a random trivial one 79\% of the time.}
\end{figure}

Thresholding the regression output at 0.5 gives an AUC of 0.77, so the dedicated classifier is
only slightly better. We use both and require them to agree (Section~8).

\section{Getting 36,383 structures}
The list of 36,383 Materials Project IDs (a subset of the 46,744 IDs used by CGCNN) contains IDs
only, so the structures have to be fetched. We do it in two parts, both automatically.

\paragraph{From JARVIS (\code{build_mp_set.py}).}
JARVIS stores the Materials Project ID each entry came from. 18,354 IDs on the list match a
JARVIS entry, and the CIF is written from the JARVIS structure. 7,163 of
these already have a DFT spillage, most of them in our training data.

\paragraph{From the Materials Project API (\code{download_mp.py}).}
The other 18,029 IDs are downloaded from the Materials Project \cite{mp} with the official \code{mp-api} client and a free API key,
in batches of 200:
\begin{lstlisting}[language=Python]
with MPRester(key) as mpr:
    for chunk in chunks(todo, 200):
        for d in mpr.materials.summary.search(material_ids=chunk,
                fields=["material_id", "structure", "formula_pretty", "band_gap"]):
            d.structure.to(filename=f"{d.material_id}.cif")
\end{lstlisting}
IDs that are no longer current are retried as old calculation IDs and as deprecated materials.
Result: 18,007 found directly, 18 as deprecated materials, 4 not found anywhere. The download
took about 3 minutes.

\begin{center}\small
\begin{tabular}{lr}
\toprule
step & time on the laptop\\
\midrule
API download, 18,025 structures & 3 min\\
features, 18,354 JARVIS structures (10.6 atoms on average) & 17 min\\
features, 18,025 MP structures (39 atoms on average) & 55 min\\
prediction, both models, all 36,379 & about 2 h (on the CPU; see Section 10)\\
\bottomrule
\end{tabular}
\end{center}
Feature time grows with the number of atoms (one Voronoi construction per atom), which is why
the MP half took three times longer.

\section{Predictions and flags}
For every structure we output, in \code{predictions.csv}: the predicted spillage, the
classifier probability, the DFT band gap (JARVIS OptB88vdW where available, otherwise the
Materials Project PBE gap; the gap is looked up, not predicted), the DFT spillage if JARVIS has
one, and whether the material was in our training data.

\paragraph{Sanity check.} The 710 list materials that were in our test split give MAE 0.403,
the same as the test set. BaMg$_2$Bi$_2$ is on the list.

\paragraph{From 29,216 to 44.}
29,216 materials have no DFT spillage anywhere. 3,063 of them are flagged by both models
(predicted spillage $>0.5$ and $P>0.5$). Most of these are metals: the model never sees the
band gap and 80\% of its training data are metals, so on its own it cannot tell a topological
insulator from a metal. We therefore keep a small band gap, $0 < E_g \le 0.5$~eV, which leaves
123, and then flag three kinds of prediction the model has no basis for:
\begin{itemize}
\item \textbf{No element with $Z\ge 50$.} SOC is too weak to invert bands. The model predicts
about 2.7 for every pure-carbon structure, because the only pure carbon in its training data is
a metal with spillage 2.0.
\item \textbf{f-electron elements} (U, Ce, La, \dots). All 43 uranium compounds in the training
data are metals with large spillage, so the model also marks insulating uranium oxides as
topological.
\item \textbf{Rarely seen elements}, present in fewer than 20 training materials.
\end{itemize}
44 candidates pass (\code{candidates_44.csv}). They are dominated by Bi, Te, Se, Pb and Sn
compounds, which is where topological insulators are usually found.

\paragraph{The gap window is too strict.} BaMg$_2$Bi$_2$ is not among the 44 for two reasons:
it already has a DFT spillage, and its JARVIS gap (0.60~eV) is above the cutoff. Of the 118
list materials with a known DFT spillage above 0.5 and a non-zero gap, 20 have a gap above
0.5~eV, so the cutoff drops about one in six real cases. A 1~eV window gives 192 flagged
materials, 97 of which contain a heavy element and no f-electrons.

\section{Checks against known materials}
\begin{center}\small
\begin{tabular}{llll}
\toprule
material & predicted spillage & independent information & verdict\\
\midrule
Mg$_3$Bi$_2$ (mp-569018) & 1.31, $P=0.99$ & $\mathbb{Z}_2 = 1{;}000$ (Materials Cloud); ARPES \cite{mg3bi2} & correct\\
BaNaBi (mp-31235) & 1.36, $P=0.87$ & $\mathbb{Z}_2 = 1{;}000$ (Materials Cloud) & correct\\
PbBi$_2$Se$_4$ (mp-675543) & 1.24, $P=0.96$ & reported topological insulator \cite{pbbi2se4} & correct\\
RbBi (mp-31105) & 1.64, $P=1.00$ & $\mathbb{Z}_2 = 0{;}000$ (Materials Cloud) & false positive\\
Bi$_4$RuI$_2$ (mp-541771) & 1.47, $P=1.00$ & $\mathbb{Z}_2 = 0{;}000$ (Materials Cloud) & false positive\\
\bottomrule
\end{tabular}
\end{center}
The $\mathbb{Z}_2$ invariants were looked up by P.~Li in Materials Cloud \cite{mcloud} for the
top ten candidates; six of the ten are not in that database. $1{;}000$ means a strong topological
insulator, $0{;}000$ trivial. We checked that our Mg$_3$Bi$_2$ (P$\bar3$m1) and PbBi$_2$Se$_4$
(layered R$\bar3$m) structures are the phases studied in those papers. Two hits and two false
positives among four checkable top candidates is consistent with an AUC near 0.8: the list is
enriched in topological materials, not a list of confirmed ones. The Topological Quantum
Chemistry database \cite{tqc} would allow a larger check.

\section{Comparison with the original OGCNN predictions}
S.~Roonasi earlier ran OGCNN on the same 36,383 IDs. Both sets of predictions cover 36,379
materials.

\begin{center}\small
\begin{tabular}{lcc}
\toprule
 & this work & original OGCNN \cite{roonsai}\\
\midrule
mean predicted spillage & 0.40 & 0.26\\
materials predicted above 0.5 & 10,132 & 5,586\\
\quad of which in both & \multicolumn{2}{c}{3,708}\\
negative predictions (unphysical) & 4,921 & 4,478\\
agreement between the two & \multicolumn{2}{c}{Pearson $r$ = 0.49, Spearman $\rho$ = 0.51}\\
MAE vs DFT, 710 materials in our test split & 0.403 & 0.382\\
our 44 candidates also above 0.5 & 44 & 34\\
BaMg$_2$Bi$_2$ (DFT 2.075 \cite{choudhary2019}) & 1.98 & 2.32\\
\bottomrule
\end{tabular}
\end{center}

\begin{figure}[h]
\centering\includegraphics[width=0.85\textwidth]{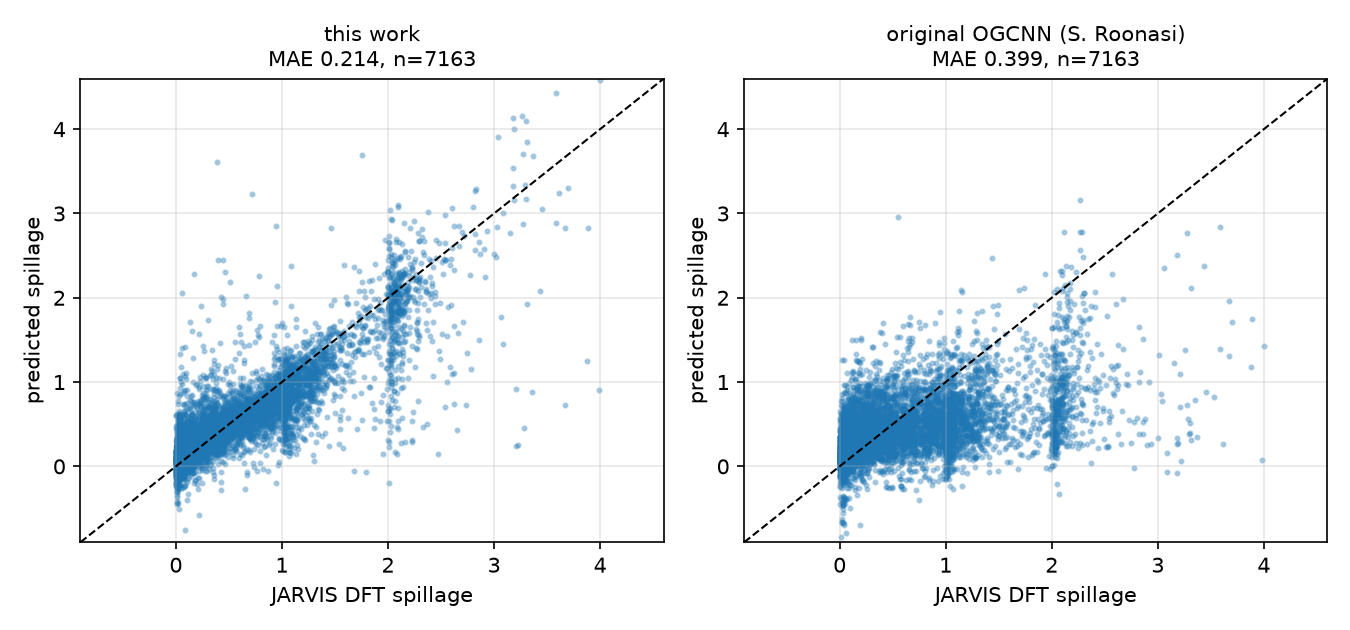}
\caption{Both models against DFT for the 7,163 list materials that have a JARVIS spillage. Most
of these were in our training data, so the left panel is optimistic for this work.}
\label{fig:both}
\end{figure}

Two cautions. On the 710 materials our model never trained on, the original predictions are
slightly closer to DFT (0.38 vs 0.40), but we do not know which materials the original model
was trained on, so this is not yet a fair comparison. On all 7,163 materials with a DFT
spillage our MAE is 0.21 against 0.40, but that is mostly because our model trained on them
(Figure~\ref{fig:both}). A fair comparison needs both models trained and tested on the same
split. The two models agree on the broad picture (34 of our 44 candidates are also above 0.5 in
the original predictions, including Mg$_3$Bi$_2$, BaNaBi and PbBi$_2$Se$_4$) but disagree on
individual materials more than either disagrees with DFT, which says again that one prediction
for one material should not be trusted on its own.

\section{What is new here, and what is not}
\begin{enumerate}
\item \textbf{Automated crystal structure collection.} Half of the 36,379 structures are downloaded
through the Materials Project API and half are looked up from JARVIS, with no manual step.
\item \textbf{Automated training set.} The 11,376 training structures and labels are built from
JARVIS in seconds.
\item \textbf{Two outputs plus the band gap.} OGCNN's code already supports a classification
mode; we train and apply both modes and report the predicted spillage, the probability and
the DFT band gap side by side for every material.
\item \textbf{Flags.} Predictions outside what the model has seen (no heavy element, f-electron
elements, rare elements, wrong gap range) are marked rather than reported as candidates.
\item \textbf{Code changes} that make OGCNN run on current software and on Materials Project
CIFs, and cut repeated feature computation (Section~5).
\end{enumerate}
What is not new: the neural network, its features and its hyperparameters are exactly those of
Ref.~\cite{ogcnn}, and the accuracy is similar to CGCNN's on this target. The improvements so
far are in the workflow around the model, not yet in the model code, e.g.\ adding SOC in terms of
heavy atoms with $Z\ge65$.

\section{Limitations and next steps}
\begin{itemize}
\item \textbf{The model does not know the band gap.} The gap is used only as a filter after
prediction. Adding it as an input is straightforward: one extra number per crystal, joined to
the crystal vector after pooling in \code{model.py}, read from an extra column of
\code{id_prop.csv}. JARVIS (OptB88vdW) and Materials Project (PBE) gaps are computed
differently, which has to be handled.
\item \textbf{The model does not know about relativity.} The structure carries no information
on SOC and the 92 atomic features barely separate heavy elements. The simplest fix is an extra
column in \code{atom_init.json} with an atomic SOC strength; \code{main.py} adapts to the new
vector length automatically. A fuller version splits the $p$, $d$, $f$ slots of the OFM into
$j=\ell\pm\tfrac12$ subshells, the fully relativistic picture.
\item \textbf{Negative predictions.} The regression output is unbounded; a non-negative output
layer would remove about 4,900 unphysical values.
\item \textbf{Gap window} should be widened from 0.5 to about 1~eV (Section~8).
\item \textbf{Prediction ran on the CPU} because \code{predict_dir.py} does not move the model to
the GPU; on the GPU it should take minutes.
\item \textbf{DFT checks.} A few of the 44 candidates can be computed with the QE pipeline of
Ref.~\cite{nguyen} to measure how often the short list is right.
\end{itemize}

\section{How to reproduce it}
Everything runs in WSL (Ubuntu) on a laptop with an Intel i7-14650HX (24 threads), 32~GB RAM
and an NVIDIA RTX 4060 Laptop GPU (8~GB).
\begin{lstlisting}[language=bash]
# environments: ogcnn (python 3.11, torch 2.6 + CUDA 12.4, pymatgen, jarvis-tools)
#               mpapi  (mp-api, only for the download)
source ~/miniforge3/bin/activate ogcnn
git clone -b Orbital-Graph-Convolutional-Neural-Network \
    https://github.com/RishikeshMagar/OGCNN && cd OGCNN
git apply ogcnn_changes.diff
# 1. training set from JARVIS (7 s) and features (7 min, 12 processes)
python make_ogcnn_dataset.py --task regression --out ~/spillage_all
python precompute_features.py ~/spillage_all 12
# 2. train (about 1 h each); outputs go to the current folder
mkdir run_reg && cd run_reg
python ../main.py --task regression --epochs 100 -b 32 --train-ratio 0.8 \
    --val-ratio 0.1 --test-ratio 0.1 ~/spillage_all > train.log
# (same with --task classification and id_prop_classification.csv)
# 3. structures for the list: JARVIS half, then the MP half (needs ~/.mp_api_key)
python build_mp_set.py
conda activate mpapi && python download_mp.py && conda activate ogcnn
# 4. features, predictions, flags
python precompute_features.py mp_pred/cifs_mp 12
python predict_dir.py run_reg/model_best.pth.tar mp_pred/cifs_mp pred_regression_mp.csv
python merge_preds.py && python candidates.py
\end{lstlisting}

\section*{Glossary}
\begin{description}[style=nextline,leftmargin=1.5em,font=\normalfont\bfseries]
\item[Spillage $\eta$] How much the filled electronic states change when SOC is considered,
maximised over the Brillouin zone. Above about 0.5 suggests a band inversion.
\item[Crystal graph neural network] A network that treats a crystal as atoms (nodes) linked to their
neighbours (edges) and repeatedly mixes each atom's description with its neighbours'.
\item[OGCNN / CGCNN] Orbital / Crystal Graph Convolutional Neural Network. OGCNN adds the
orbital field matrix to CGCNN.
\item[One-hot encoding] Writing a value as a row of boxes, all 0 except a 1 in the box (bin) the
value falls into.
\item[Feature] A number describing an atom, a bond or a crystal that the CNN reads.
\item[Epoch] One pass of the CNN over all training datasets.
\item[Training / validation / test set] Materials used to fit the CNN / to choose the best
epoch / only to measure the final error, i.e.\ MAE.
\item[MAE] Mean absolute error: the average size of the difference between prediction and DFT.
\item[MAD] Mean absolute deviation: the MAE of always predicting the average. A model must beat
it to be useful.
\item[ROC AUC] Area under the curve (AUC) of caught positives against false alarms; 0.5 is guessing,
1.0 is perfect.
\item[False positive] A material the model calls topological but that is not.
\item[$\mathbb{Z}_2$ invariant] Four numbers $(\nu_0;\nu_1\nu_2\nu_3)$ classifying a 3D topological insulator;
$\nu_0=1$ means a strong topological insulator.
\item[API key] A personal key code that lets a program download data from a server.
\end{description}

\section*{Acknowledgements}
We thank S.~Roonasi for the original OGCNN predictions \cite{roonsai} and D.~Q.~Nguyen for the
QE spillage pipeline \cite{nguyen}. JARVIS-DFT and the
Materials Project provided the data; the OGCNN code is by Karamad \emph{et al.}
Scripts and parts of this text were drafted with the help of an AI assistant (Claude,
Anthropic) and checked by the authors.


\begin{thebibliography}{99}\small
\bibitem{spillage} J.~Liu and D.~Vanderbilt, Phys.\ Rev.\ B \textbf{90}, 125133 (2014).
\bibitem{choudhary2019} K.~Choudhary, K.~F.~Garrity, and F.~Tavazza, Sci.\ Rep.\ \textbf{9}, 8534 (2019).
\bibitem{choudhary2021} K.~Choudhary, K.~F.~Garrity, N.~J.~Ghimire, N.~Anand, and F.~Tavazza, Phys.\ Rev.\ B \textbf{103}, 155131 (2021).
\bibitem{ogcnn} M.~Karamad, R.~Magar, Y.~Shi, S.~Siahrostami, I.~D.~Gates, and A.~Barati Farimani, Phys.\ Rev.\ Materials \textbf{4}, 093801 (2020).
\bibitem{cgcnn} T.~Xie and J.~C.~Grossman, Phys.\ Rev.\ Lett.\ \textbf{120}, 145301 (2018).
\bibitem{ofm} T.~L.~Pham \emph{et al.}, Sci.\ Technol.\ Adv.\ Mater.\ \textbf{18}, 756 (2017).
\bibitem{alignn} K.~Choudhary and B.~DeCost, npj Comput.\ Mater.\ \textbf{7}, 185 (2021).
\bibitem{jarvis} K.~Choudhary \emph{et al.}, npj Comput.\ Mater.\ \textbf{6}, 173 (2020).
\bibitem{mp} A.~Jain \emph{et al.}, APL Mater.\ \textbf{1}, 011002 (2013).
\bibitem{nguyen} D.~Q.~Nguyen and P.~C.~H.~Li, ``Calculation of DFT Spin--Orbit Spillage with Quantum ESPRESSO,'' arXiv:2609.04517 (2026).
\bibitem{mg3bi2} T.-R.~Chang \emph{et al.}, Adv.\ Sci.\ \textbf{6}, 1800897 (2019).
\bibitem{pbbi2se4} Sci.\ Rep.\ \textbf{10} (2020), doi:10.1038/s41598-020-64742-6.
\bibitem{mcloud} L.~Talirz \emph{et al.}, Sci.\ Data \textbf{7}, 299 (2020).
\bibitem{tqc} B.~Bradlyn \emph{et al.}, Nature \textbf{547}, 298 (2017); M.~G.~Vergniory \emph{et al.}, Nature \textbf{566}, 480 (2019).
\bibitem{roonsai} S.~Roonasi, S.~Rehmat, H.~Kaur, K.~H.~Wong, and P.~C.~H.~Li, ``Topological quantum materials for
chemical sensing,'' The International Conference on Chemical Engineering and Environmental
Technology (ICCEET-26), Hong Kong, November 5--6, 2026.
\end{thebibliography}
\end{document}